\documentclass[11pt]{article}
\usepackage[margin=2.4cm]{geometry}
\usepackage{amsmath,amssymb,booktabs,graphicx,xcolor}
\usepackage[colorlinks=true,linkcolor=blue!50!black,citecolor=blue!50!black,urlcolor=blue!50!black]{hyperref}
\newcommand{\KR}{K_{\mathrm{RANN}}}
\title{How Much of Nature Is Outside Our Equation?\\
A Relative Complexity Measure and a Decision Map for\\
Open-Equation Simulation, Neural Residual Correction, and an Explicit Error Term}
\author{Soegianto Soelistiono\\
\small Department of Physics, Faculty of Science and Technology, Universitas Airlangga, Surabaya, Indonesia\\
\small \texttt{soegianto@fst.unair.ac.id}}
\date{23 December 2026}
\begin{document}
\maketitle

\begin{abstract}
Physical analysis today follows two largely separate paths. In the first, a
natural phenomenon is reduced to differential equations and, after
approximation on paper, to a single closed-form equation. In the second, the
phenomenon is learned directly from data by an intelligent system, here an
artificial neural network (ANN). We study a unification of the two paths,
\begin{equation*}
\text{analysis of nature}\;=\;\text{open equation (simulation)}\;+\;\text{ANN}\;+\;\delta,
\end{equation*}
in which an iterative simulation carries the known basic law of each event, an
ANN learns the patterned residual against observed data, and an explicit term
$\delta$ records what remains unexplained. The framework is called RANN
(Residual Artificial Neural Network). Its central question is diagnostic:
before solving a case, can we detect which strategy it needs --- the equation
alone, the ANN alone, the combined form, or an honest admission of a
predictability limit? We define a relative complexity measure
$\KR=\sqrt{A^{2}+D^{2}}$, where $A$ is the relative load carried by the ANN
correction and $D$ the relative load left as $\delta$. On the Lorenz system
($\rho=10$--$100$, three forecast horizons), $\KR$ grows from the regular to
the chaotic regime and correlates strongly in rank with the largest Lyapunov
exponent $\lambda_{1}$ (Spearman $0.85$--$0.98$ outside a periodic window),
with the Kolmogorov--Sinai entropy, the Kaplan--Yorke dimension, and
permutation entropy. A periodic window at $\rho=100$, where
$\lambda_{1}\approx0$ but $\KR$ remains high, and a sensitivity test in which
$\KR$ moves from $0$ to $1.05$ as the model error grows from $0$ to $20\%$ on
the same system, show that $\KR$ is not an intrinsic, universal complexity of
the system. It is the complexity of the system \emph{relative to the chosen
open equation}, horizon, and data protocol: how much of nature lies outside
our equation and must be carried by ANN${}+\delta$. A second experiment maps
one everyday family of cases, falling bodies from vacuum to drag, turbulent
gusts, fluttering paper, and a tumbling, bouncing die, onto a two-axis
$(K,D)$ decision map. Vacuum falling lies in the equation-alone region
($K=0.002$); drag and gusts lie in the combined region ($K\approx0.13$--$0.19$,
$D<0.07$), where the combined strategy beats the ANN alone by up to a factor of
seven; paper and die lie in the large-$\delta$ region ($D=0.71$ and $0.37$),
where no strategy is accurate and the honest solution is to state the
predictability limit or to sense the hidden variables. A Lyapunov exploration
further gives a provisional applicability condition $\lambda T\lesssim0.3$ for
the correction loop. The measure, the map, and their limits are stated
explicitly so that the claim can be tested, and corrected, on further systems
and on field data.
\end{abstract}

\noindent\textbf{Keywords:} complexity measure; residual learning; neural
networks; open equations; simulation; Lyapunov exponent; chaos; model
discrepancy; decision map

\section{Introduction: two paths, one equation}

For three centuries the dominant image of a physical law has been a closed
equation: a single formula, derived on paper, that returns the answer when the
variables are inserted. To obtain it, the derivation must simplify ---
linearise, neglect friction, assume symmetry, fix boundary conditions. The
laboratory of the closed equation is paper, and its approximation is strong:
nature is made to fit the formula. Within its domain this is magnificent; the
fall of a body in vacuum, $x=v_{0}\sqrt{2h/g}$, is exact and complete. But the
domain is narrow. As soon as air, rotation, contact, or turbulence enters,
variables appear that the closed equation does not contain, and the formula
falls silent or, worse, answers wrongly with full confidence.

The second path is younger. A phenomenon is recorded as data and an
intelligent system, here an artificial neural network, learns the mapping
directly. This path needs no derivation and tolerates variables nobody has
named, but it also knows no law: outside the experienced data it extrapolates
without a compass, and it cannot say which part of its answer is physics and
which part is memorised accident.

The proposal examined in this paper is that the two paths be joined into one
equation, and that the laboratory of the future equation be computation:
\begin{equation}
\text{analysis of nature}\;=\;\text{open equation (simulation)}\;+\;\text{ANN}\;+\;\delta .
\label{eq:payung}
\end{equation}
An \emph{open equation} is an equation that is not closed into a single
formula but opened into an iterative simulation: every component of the system
is advanced step by step by its own basic equation or basic logic, as in a
many-ball billiard, a cellular automaton, or a particle simulation of a fluid,
none of which possesses a closed form. The approximation then no longer
forces: it approaches step by step, and its error can be measured at each
stage. The ANN reads the residual between the simulation and observed data ---
the trace left by the many fine variables of nature that our sensors cannot
yet register --- and learns its pattern. The term $\delta$ is written into the
equation itself, decomposed into measurement, model, and data parts, as an
explicit admission of what remains unexplained. We call this framework RANN,
for Residual Artificial Neural Network.

Joining the paths, however, immediately raises a practical question that a
slogan cannot answer. For a given case in nature, which solution is the right
one?
\begin{enumerate}
\item the equation $f(x)$ alone;
\item the ANN alone;
\item the combined form, simulation $+$ ANN $+$ $\delta$; or
\item none of these, because the case is chaotic at the requested horizon and
the honest answer is a predictability limit?
\end{enumerate}
Choosing wrongly is costly in both directions: adding an ANN to an already
exact equation only adds ways to be wrong, while trusting a closed equation in
a regime full of hidden variables produces confident error. This paper
therefore does not primarily propose a new predictor. It proposes a
\emph{detector} and a \emph{map}: a measurable number, computed from inside
the combined equation itself, that indicates how complex the case is relative
to our equation, and a map from that number to the appropriate strategy.

The guiding conjecture, stated before the experiments, is simple: \emph{if the
ANN${}+\delta$ part is large relative to the open equation, the system is
complex or chaotic, and this should already be detectable with the Lyapunov
exponent.} Sections 2--3 formulate the framework and the measure, Section 4
places it honestly among prior work, Sections 5--7 test the conjecture on the
Lorenz system and on falling bodies up to a die, and Section 8 states the
decision map, its provisional thresholds, and its limits.

\section{The combined equation}

Let $y$ be the quantity to be predicted for input $x$, $f(x;\theta)$ the output
of the open equation (an iterative simulation, or in simple cases a closed
formula), and $y_{\mathrm{field}}$ observed data. The residual at correction
round $k$ is $r^{(k)}=y_{\mathrm{field}}-\hat y^{(k)}(x)$, and a sigmoid ANN
$g$ learns the patterned part of that residual. In one line, with all
variables shown,
\begin{equation}
\hat y^{(k+1)}(x)=f(x;\theta)
+W_{3}^{(k)}\sigma\!\left(W_{2}^{(k)}\sigma\!\left(W_{1}^{(k)}
\begin{bmatrix}x\\ y_{\mathrm{field}}-\hat y^{(k)}(x)\end{bmatrix}
+b_{1}^{(k)}\right)+b_{2}^{(k)}\right)+b_{3}^{(k)}
+\delta_{\mathrm{meas}}+\delta_{\mathrm{model}}+\delta_{\mathrm{data}},
\label{eq:rann}
\end{equation}
with $\sigma(z)=1/(1+e^{-z})$. Three remarks fix the meaning of the symbols.
First, $k$ is an index of our correction loop, not a physical quantity: it
measures our knowledge of nature, not nature. The residual is a training
target on training points, not a free input at prediction points; using it as
the latter would be target leakage. In practice the loop is run in damped
form, $\hat y^{(k+1)}=\hat y^{(k)}+\alpha g_{k}(x)$, whose convergence
requires the correction to be aligned with the remaining error
($\rho_{k}>0$) and $0<\alpha<2\rho_{k}/\gamma_{k}$, with $\gamma_{k}$ the
relative gain of the correction; the error then contracts towards a floor
$\delta_{\min}\ge0$ set by measurement noise, missing physics, and finite
data. Second, dimensions are guarded at the doors: $f$, the ANN correction,
and $\delta$ all carry the dimension of $y$, while inside the network the
computation is dimensionless (normalised inputs, pure-number sigmoid), so the
weights and biases have no fixed physical dimension. Third, the ANN term is
read physically as a \emph{learned perturbation} of $f$: as the van der Waals
terms $a$ and $b$ perturb the ideal gas law, the ANN perturbs the open
equation, except that this perturbation is learned from data rather than
derived from a molecular picture, and its physical interpretation must be
earned afterwards. A residual with a simple pattern is an invitation to find
the next $a$ and $b$.

The framework is intended for \emph{sensitive but regular} systems, whose
residual is patterned and learnable, not for chaotic attractors, where a small
difference grows as $e^{\lambda t}$ and yesterday's residual has changed its
face today. Section 5.3 quantifies this boundary.

\section{A relative complexity measure}

``Large'' in the conjecture must be made operational. On test data, let $f$ be
the open-equation output, $g$ the ANN correction, and $e=y-f-g$ the realised
$\delta$. Define
\begin{equation}
A=\frac{\mathrm{RMS}(g)}{\mathrm{sd}(f)},\qquad
D=\frac{\mathrm{RMS}(e)}{\mathrm{sd}(f)},\qquad
\boxed{\;\KR=\sqrt{A^{2}+D^{2}}
=\frac{\sqrt{\mathrm{RMS}(g)^{2}+\mathrm{RMS}(e)^{2}}}{\mathrm{sd}(f)}\;}
\label{eq:K}
\end{equation}
$A$ is the correction load the ANN succeeded in learning, $D$ the load left as
$\delta$, and $\KR$ their combination. The quadrature form prevents $g$ and
$e$ of opposite sign from cancelling; the denominator $\mathrm{sd}(f)$ makes
$\KR$ dimensionless and ties it to the scale of the predicted quantity.

One identity must be stated openly. Since $y-f=g+e$,
\begin{equation}
K_{\mathrm{total}}\equiv\frac{\mathrm{RMS}(y-f)}{\mathrm{sd}(f)},\qquad
K_{\mathrm{total}}^{2}=A^{2}+D^{2}
+2\,\frac{\langle g,e\rangle}{\mathrm{sd}(f)^{2}} .
\label{eq:identity}
\end{equation}
When the learned correction and the remaining $\delta$ are nearly
uncorrelated, $\KR\approx K_{\mathrm{total}}$: the measure is, at bottom, the
\emph{relative residual load of the open equation}, split into the part the
ANN learned ($A$) and the part left behind ($D$). This is not a hidden
weakness but its exact meaning: $\KR$ measures how far our open equation is
from the field, and the split shows how much of that distance the ANN can
recover and how much remains $\delta$. The pair $(K,D)$, not $K$ alone, is the
coordinate on the decision map, because a large $K$ with small $D$ (a wrong
but correctable equation) demands a different strategy from a large $D$ (an
uncorrectable remainder).

\section{Position among prior work}

Residual learning is not new, and this paper does not claim it as such.
$\Delta$-machine learning \cite{ramakrishnan2015} trains a model on the
difference between a cheap and an accurate calculation and predicts their sum;
its residual is between two calculations, not between an equation and the
field, and it carries no explicit $\delta$. Residual physics
\cite{zeng2020} predicts, with a deep network, a residual
$\|v_{x,y}\|=\|\hat v_{x,y}\|+\delta_{i}$ over a ballistic controller for
robot throwing; it is the closest relative in structure, but its output is a
control parameter, its network input is an image rather than an explicit field
residual, and it formulates no correction iteration, dimensional analysis, or
remaining-error term. APHYNITY \cite{yin2021} and universal differential
equations \cite{rackauckas2020} place the network inside the dynamics,
supplying missing terms of a differential equation; they are technically more
advanced as dynamics models, and they already embody the idea that the future
equation is iterative and computational. Kennedy and O'Hagan
\cite{kennedy2001} wrote, a quarter century ago,
$y_{\mathrm{field}}=\text{simulator}+\delta(x)+\varepsilon$ in a Bayesian
calibration framework; the discrepancy term itself is therefore not new,
although there it is a Gaussian process, not a learned ANN correction with a
decomposed $\delta$ of the dimension of $y$. Physics-informed neural networks
\cite{raissi2019} and physics-informed machine learning generally
\cite{karniadakis2021} put the physics into the loss as a residual that
supervises the network, the opposite direction from RANN, where the ANN
computes the residual of the equation against the field.

What remains distinctive, and what this paper tests, is the synthesis and its
diagnostic use: the two-path unification stated as one open equation
\eqref{eq:payung}--\eqref{eq:rann}; $\delta$ written and decomposed inside the
equation; the interpretation of the ANN as a learned perturbation carrying the
trace of unsensed variables; a complexity number $\KR$ computed from inside
the equation and checked against Lyapunov-type detectors; and a decision map
from that number to the choice among equation alone, ANN alone, the combined
form, and an admitted predictability limit. The name RANN risks confusion with
recurrent networks; it is retained here as the author's working name, with the
descriptive content carried by the definitions above.

\section{Test I: the Lorenz system}

\subsection{Protocol}
The Lorenz system \cite{lorenz1963} with $\sigma=10$, $\beta=8/3$, and
$\rho\in\{10,15,18,20,22,24,26,28,32,35,40,45,50,60,70,80,90,100\}$ was
integrated by RK4 with $dt=0.005$. The task is to predict $x(t+T)$,
$T\in\{0.25,0.5,1.0\}$, from $3{,}000$ random initial states in a box
comparable to the attractor. The open equation $f$ is the same Lorenz
integration with $\rho$ in error by $-10\%$, representing an equation whose
structure is right but whose content is incomplete, as ours is against nature.
A sigmoid ANN $4$--$32$--$32$--$1$ with inputs $[x,y,z,f]$ learns the residual
$y-f$ (Adam, 350 epochs, 60/40 train/test split, mean of three seeds); $A$,
$D$, and $\KR$ are computed on test data. Classical comparators per $\rho$ are
the full Lyapunov spectrum by the Benettin method \cite{benettin1980}, the
Kolmogorov--Sinai entropy $h_{KS}$ as the sum of positive exponents
\cite{pesin1977}, the Kaplan--Yorke dimension $D_{KY}$ \cite{kaplan1979}, and
normalised permutation entropy (order 4, delay 5) \cite{bandt2002}.
Sensitivity was tested at $\rho=28$, $T=0.5$, varying the model error from
$0$ to $20\%$ and the ANN hidden width from $4$ to $64$. All data are
simulated; there is no measurement noise in this test.

\subsection{Results}
\begin{table}[htbp]\centering\small
\caption{Relative complexity and classical comparators, Lorenz, $T=0.5$,
$f$ with $\rho$ in error by $-10\%$. $D_{KY}=0$ for $\rho<24$ (fixed-point
attractor). The row $\rho=100$ is a periodic window.}
\begin{tabular}{rrrrrrrrr}
\toprule
$\rho$ & $\lambda_{1}$ & $h_{KS}$ & $D_{KY}$ & perm.\ ent. & $A$ & $D$ & $\KR$ & $K_{\mathrm{total}}$\\
\midrule
10 & $-0.596$ & 0.000 & 0.00 & 0.11 & 0.172 & 0.042 & 0.177 & 0.184\\
15 & $-0.351$ & 0.000 & 0.00 & 0.23 & 0.235 & 0.088 & 0.251 & 0.256\\
18 & $-0.229$ & 0.000 & 0.00 & 0.34 & 0.276 & 0.155 & 0.318 & 0.333\\
20 & $-0.156$ & 0.000 & 0.00 & 0.68 & 0.292 & 0.180 & 0.345 & 0.353\\
22 & $-0.086$ & 0.000 & 0.00 & 0.69 & 0.315 & 0.268 & 0.415 & 0.434\\
24 & 0.717 & 0.717 & 2.05 & 0.61 & 0.358 & 0.371 & 0.517 & 0.548\\
26 & 0.824 & 0.824 & 2.06 & 0.63 & 0.387 & 0.388 & 0.549 & 0.547\\
28 & 0.886 & 0.887 & 2.06 & 0.65 & 0.415 & 0.438 & 0.604 & 0.623\\
32 & 0.999 & 1.001 & 2.07 & 0.66 & 0.480 & 0.447 & 0.656 & 0.701\\
35 & 1.043 & 1.043 & 2.07 & 0.68 & 0.522 & 0.437 & 0.681 & 0.694\\
40 & 1.150 & 1.150 & 2.08 & 0.69 & 0.495 & 0.451 & 0.670 & 0.641\\
45 & 1.220 & 1.220 & 2.08 & 0.71 & 0.510 & 0.423 & 0.663 & 0.641\\
50 & 1.271 & 1.276 & 2.09 & 0.72 & 0.509 & 0.460 & 0.687 & 0.670\\
60 & 1.411 & 1.411 & 2.09 & 0.73 & 0.510 & 0.391 & 0.643 & 0.664\\
70 & 1.489 & 1.489 & 2.10 & 0.75 & 0.563 & 0.313 & 0.645 & 0.624\\
80 & 1.468 & 1.468 & 2.10 & 0.76 & 0.654 & 0.342 & 0.738 & 0.745\\
90 & 1.397 & 1.402 & 2.09 & 0.80 & 0.669 & 0.406 & 0.783 & 0.832\\
100 & 0.004 & 0.004 & 1.13 & 0.77 & 0.681 & 0.331 & 0.757 & 0.786\\
\bottomrule
\end{tabular}
\end{table}

\begin{table}[htbp]\centering\small
\caption{Spearman rank correlation of $\KR$ with classical complexity
measures, per horizon. $n=18$ for all $\rho$; $n=17$ without $\rho=100$.
All $p<0.001$. Correlations with $D_{KY}$ are $0.74$--$0.82$ and with
permutation entropy $0.84$--$0.94$ over the same sets.}
\begin{tabular}{lrrrr}
\toprule
& \multicolumn{2}{c}{all $\rho$} & \multicolumn{2}{c}{without $\rho=100$}\\
\cmidrule(lr){2-3}\cmidrule(lr){4-5}
$T$ & $\lambda_{1}$ & $h_{KS}$ & $\lambda_{1}$ & $h_{KS}$\\
\midrule
0.25 & 0.82 & 0.81 & 0.98 & 0.97\\
0.50 & 0.73 & 0.72 & 0.85 & 0.84\\
1.00 & 0.79 & 0.77 & 0.93 & 0.91\\
\bottomrule
\end{tabular}
\end{table}

\begin{figure}[htbp]\centering
\includegraphics[width=0.82\textwidth]{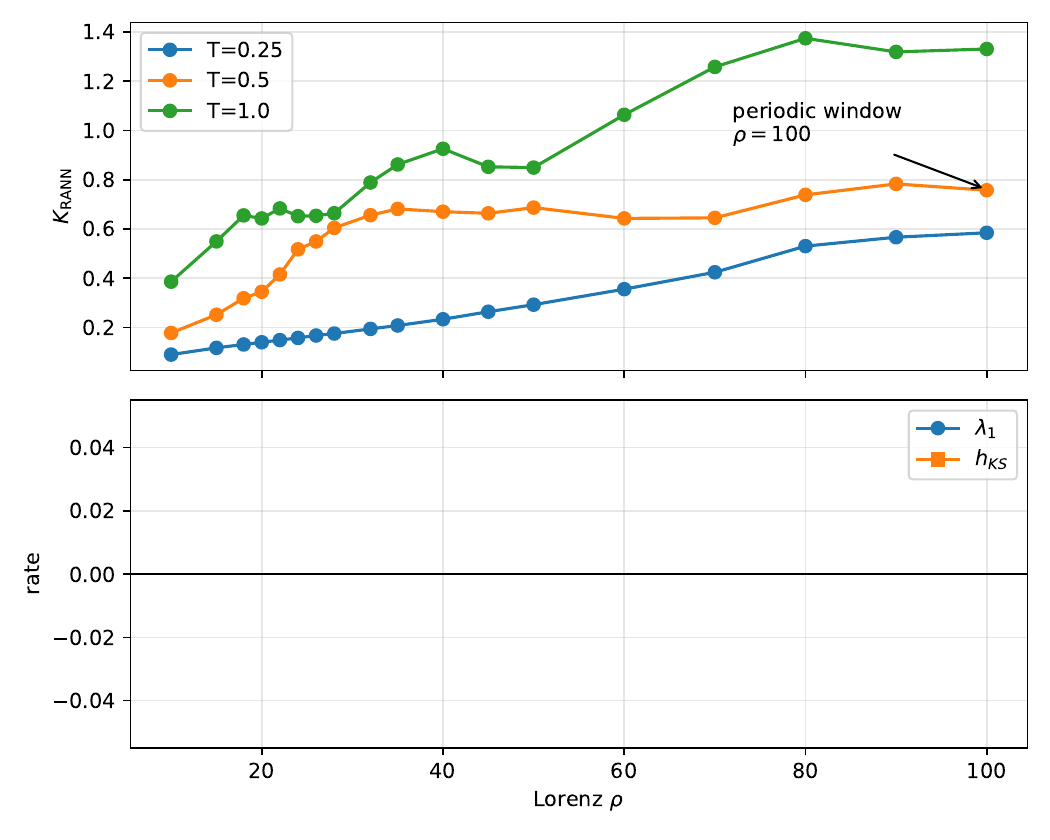}
\caption{Top: $\KR$ versus $\rho$ for three horizons. Bottom: $\lambda_{1}$
and $h_{KS}$. $\KR$ stays high at $\rho=100$ although $\lambda_{1}$ collapses
to zero --- the periodic-window counterexample.}
\label{fig:Krho}
\end{figure}

\begin{figure}[htbp]\centering
\includegraphics[width=0.96\textwidth]{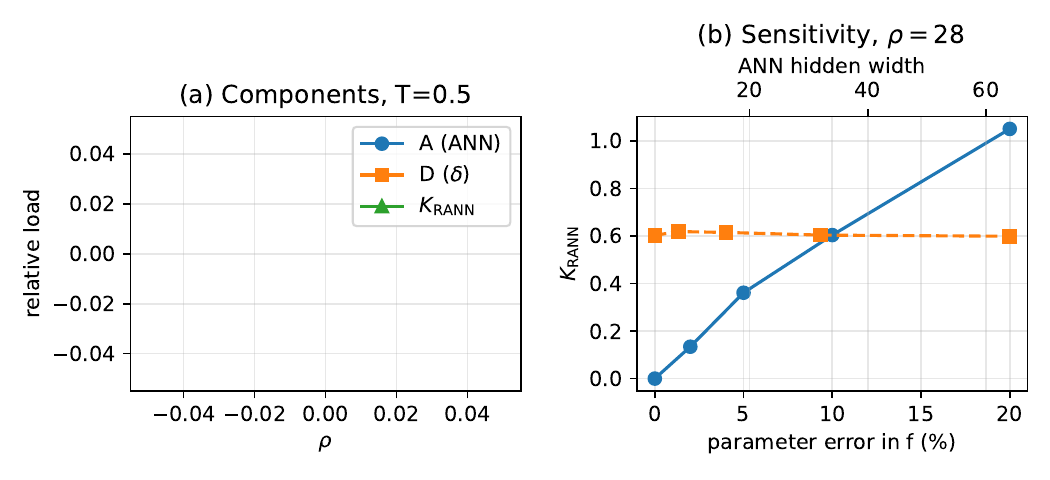}
\caption{(a) Components $A$ (ANN), $D$ ($\delta$), and $\KR$ at $T=0.5$.
(b) Sensitivity at $\rho=28$, $T=0.5$: the accuracy of the open equation moves
$\KR$ from $0$ to $1.05$, while ANN capacity barely moves it.}
\label{fig:comp}
\end{figure}

Four findings follow. \textbf{First, the conjecture is supported in
direction.} $\KR$ grows roughly monotonically from the regular to the chaotic
regime: at $T=0.5$, $\KR=0.18$ at $\rho=10$ ($\lambda_{1}=-0.60$), $0.52$ at
$\rho=24$ ($\lambda_{1}=0.72$), $0.60$ at $\rho=28$, and $0.78$ at $\rho=90$,
with strong rank correlation against $\lambda_{1}$ and $h_{KS}$
(Fig.~\ref{fig:Krho}). When ANN${}+\delta$ is large, the system does tend to
be chaotic, and Lyapunov detects it beforehand. \textbf{Second, the horizon
inflates $\KR$.} At $\rho=28$, $\KR$ rises from $0.18$ ($T=0.25$) to $0.60$
($T=0.5$) to $0.66$ ($T=1.0$); at $\rho=80$ from $0.53$ to $0.74$ to $1.37$.
$\KR$ must therefore always be reported with its $T$. \textbf{Third, the
split $A$/$D$ tells its own story.} In the regular regime $\delta$ is small
($D=0.04$ at $\rho=10$) and nearly the whole load is learned; entering chaos
$D$ jumps ($0.37$ at $\rho=24$, $0.44$ at $\rho=28$): the ANN can no longer
read the residual and $\delta$ carries it. The ratio $D/\KR$ thus marks how
far the residual has become unlearnable (Fig.~\ref{fig:comp}).
\textbf{Fourth, a counterexample fixes the boundary.} At $\rho=100$,
$\lambda_{1}\approx0.004$ and $h_{KS}\approx0$ (a periodic window, not chaos),
yet $\KR=0.76$ at $T=0.5$, as high as in the chaotic regime. The cause is not
asymptotic chaos but finite-time sensitivity and fast, large-amplitude motion,
which make a $10\%$-wrong open equation produce a large residual. Permutation
entropy registers this ($0.77$); asymptotic Lyapunov does not. $\KR$ is thus
closer to ``finite-time forecasting difficulty relative to $f$'' than to pure
asymptotic chaos.

\subsection{Sensitivity and the Lyapunov boundary}
The sensitivity test decides what $\KR$ belongs to (Fig.~\ref{fig:comp}b). On
exactly the same system ($\rho=28$, $T=0.5$, $\lambda_{1}=0.886$ fixed),
$\KR$ follows the accuracy of the open equation: $0$ for exact $f$, $0.13$ at
$2\%$ error, $0.36$ at $5\%$, $0.60$ at $10\%$, $1.05$ at $20\%$. By contrast
$\KR$ barely follows ANN capacity: hidden widths $4$--$64$ give
$\KR=0.60$--$0.62$, because a larger network only moves load from $D$ to $A$
without changing their quadrature. The second property is welcome --- the
measure is not easily gamed by enlarging the network --- but the first is
decisive: $\KR$ is not a property of the system alone, but of the pair
(system, our open equation).

\begin{figure}[htbp]\centering
\includegraphics[width=0.82\textwidth]{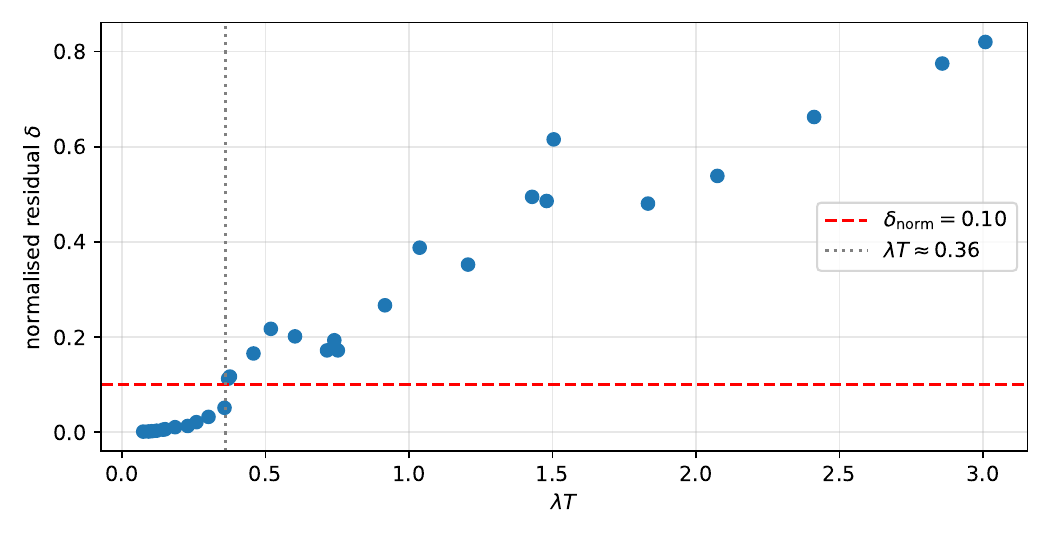}
\caption{Normalised realised $\delta$ versus $\lambda T$ on Lorenz
($\lambda>0$). The $\delta=0.10$ line is crossed at $\lambda T\approx0.36$.}
\label{fig:lamT}
\end{figure}

A companion exploration varied $\rho$ and $T$ jointly and measured the
normalised realised $\delta$. It crosses $0.10$ sharply at
$\lambda T\approx0.36$; median normalised $\delta$ is $0.004$ for
$\lambda T\in[0,0.25]$, $0.082$ for $[0.25,0.5]$, $0.20$ for $[0.5,0.75]$, and
$0.44$ for $[1,1.5]$ (Fig.~\ref{fig:lamT}). Notably the ANN never does worse
than $f$ in ratio up to $\lambda T=3$; it is the absolute $\delta$ that
explodes. The provisional applicability condition of the correction loop is
therefore
\begin{equation}
\lambda T\;\lesssim\;0.3\quad\text{for small }\delta,\qquad
\lambda T\approx0.5\ \text{a rough boundary},\qquad
\lambda T\ge1\ \text{the chaotic-attractor region,}
\end{equation}
i.e.\ the correction interval must lie well below one third of the Lyapunov
time $1/\lambda$ --- stricter than the naive $\lambda T\ll1$. Large
ANN${}+\delta$ is the mirror of chaos; $\lambda$ is its early detector.

\section{Test II: falling bodies, from vacuum to a die}

The second test asks whether one everyday family of cases already spans the
map. Bodies are released from height $h=1$--$5$~m with initial horizontal
velocity $v_{0}=0.5$--$4$~m/s; the predicted quantity $y$ is the final
horizontal position (first landing; for the die, the resting position after
bouncing). The comparison equation $f$ is the vacuum closed form
$x_{f}=v_{0}\sqrt{2h/g}$ for every regime, so that $\KR$ is comparable against
a common starting point. The ANN knows only $[h,v_{0},\text{nominal
parameters}]$; the fine variables are withheld --- initial orientation and
spin of paper and die, bounce friction, the realisation of turbulent gusts.
These are precisely the variables our sensors cannot yet register, whose trace
ANN${}+\delta$ must carry. Six regimes are simulated (2{,}400 samples each,
sigmoid ANN 32--32, 60/40 split, three seeds, 2~mm measurement noise, all data
simulated): vacuum, linear drag, quadratic drag, fluttering paper, a tumbling
and bouncing die, and random turbulent gusts. Three strategies are compared
on the same test data: $f(x)$ alone, ANN alone, and simulation $+$ ANN $+$
$\delta$.

\begin{table}[htbp]\centering\small
\caption{Falling-body regimes. MAE in metres on test data; $A$, $D$, $\KR$ as
in Eq.~\eqref{eq:K}.}
\begin{tabular}{lrrrrrr}
\toprule
Regime & MAE $f$ & MAE ANN & MAE RANN & $A$ & $D$ & $\KR$\\
\midrule
Vacuum & 0.002 & 0.030 & 0.002 & 0.000 & 0.002 & \textbf{0.002}\\
Linear drag & 0.133 & 0.021 & \textbf{0.003} & 0.185 & 0.005 & 0.185\\
Quadratic drag & 0.116 & 0.021 & \textbf{0.003} & 0.177 & 0.007 & 0.177\\
Turbulent gusts & 0.080 & 0.041 & \textbf{0.036} & 0.113 & 0.061 & 0.128\\
Tumbling die $+$ bounce & 0.505 & 0.222 & 0.222 & 0.629 & 0.373 & \textbf{0.731}\\
Fluttering paper & 1.799 & 0.401 & 0.403 & 2.231 & 0.705 & \textbf{2.340}\\
\bottomrule
\end{tabular}
\end{table}

\begin{figure}[htbp]\centering
\includegraphics[width=0.88\textwidth]{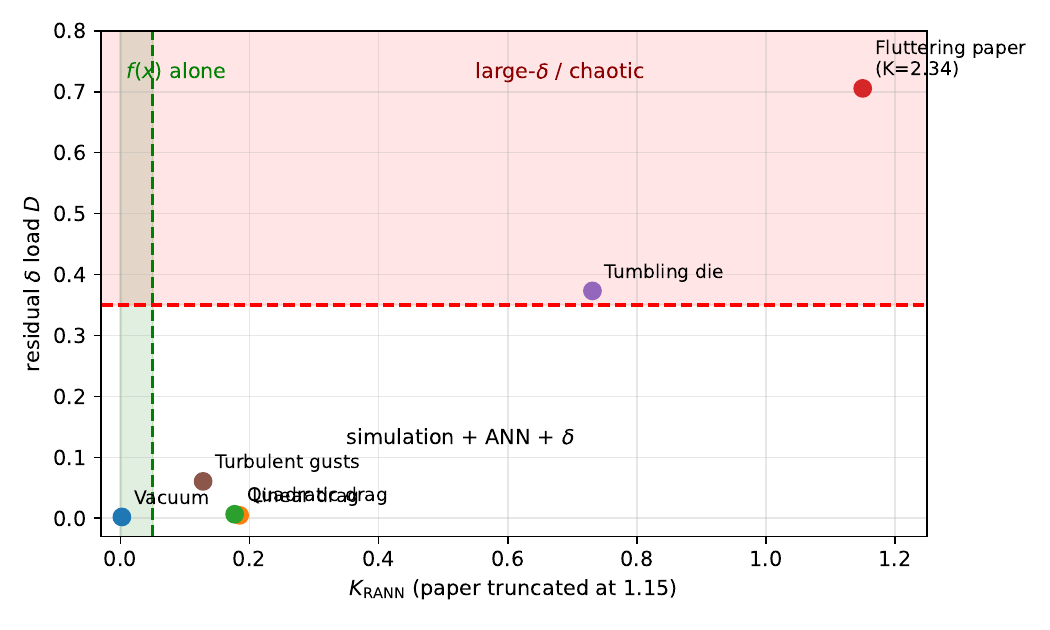}
\caption{The falling-body family on the $(K,D)$ decision map. Green:
equation-alone region ($K<0.05$). Red band: large-$\delta$ region
($D\ge0.35$). Between them, the combined simulation $+$ ANN $+$ $\delta$
region. Paper's $K=2.34$ is truncated for display.}
\label{fig:map}
\end{figure}

The regimes separate cleanly (Fig.~\ref{fig:map}). \textbf{Vacuum is the pure
$f(x)$-alone region:} $K=0.002$, the ANN correction is practically zero,
$\delta$ is only measurement noise, and the ANN alone is fifteen times worse
(MAE $0.030$ vs $0.002$~m) --- adding an ANN to a perfect closed equation only
adds ways to be wrong. \textbf{Linear and quadratic drag are the ideal
combined region:} $K\approx0.18$, almost entirely the learnable component
$A$, with $D<0.01$; the combined strategy beats the ANN alone sevenfold
(MAE $0.003$ vs $0.021$~m) because the equation carries the direction of
motion and the ANN learns only the drag difference. \textbf{Turbulent gusts
remain in the combined region, but $\delta$ begins to be felt:}
$K=0.128$, $D=0.061$; the unsensed gusts cannot be learned in full, and the
honesty of $\delta$ is not decoration. \textbf{Paper and die lie in the
large-$\delta$ region:} $D=0.71$ and $0.37$; after correction, a third to two
thirds of the equation's spread remains unexplained, and the ANN alone merely
ties the combined form ($0.401$ vs $0.403$~m; $0.222$ vs $0.222$~m) not
because it is good but because the vacuum $f$ is already too wrong to help and
both are inaccurate. The honest solution there is to state the predictability
limit, or to sense the fine variables (orientation, spin), not to enlarge the
ANN.

That a dropped die raises complexity is supported by more than $K$: the
normalised entropy of the final face is $0.999$, practically maximal (face
probabilities $0.24/0.25/0.24/0.28$ from the known inputs), and perturbing the
initial orientation by only $0.01$~rad changes the final face in $40.5\%$ of
cases and shifts the resting position by $0.039$~m on average --- the
sensitivity signature of bouncing chaos, against $0.011$~m for paper and
$0.0003$~m for gusts under the same perturbation. The paper's record
$K=2.34$ must be read with care: its $A=2.23$ is large because the mean
correction is large (paper loses its horizontal velocity and lands near the
release point, where the vacuum formula predicts far). With a better $f$ ---
a nominal drag simulation --- paper's $K$ would fall; its $D$ would not.
Hence the map is read on two axes, $(K,D)$, not one number.

\section{The decision map}

Collecting both tests, the provisional map is:
\begin{center}\footnotesize
\begin{tabular}{lll}
\toprule
Region & Signature on the map & Examples here\\
\midrule
$f(x)$ alone & $K<0.05$, $D$ at measurement-noise level & vacuum falling\\
Simulation $+$ ANN $+$ $\delta$ & moderate $K$, $D<0.35$, combined wins clearly
& drag, gusts; Lorenz $\lambda T\lesssim0.3$\\
ANN alone & no trusted $f$, abundant data & not yet represented purely\\
Chaos / large $\delta$ & $D\ge0.35$ after correction; $\lambda T\gtrsim1$
& fluttering paper, die; Lorenz $\lambda T\ge1$\\
\bottomrule
\end{tabular}
\end{center}
The thresholds $0.05$ and $0.35$ are provisional, read off these experiments;
they are not universal constants. The ANN-alone region is not yet represented
purely, because in the falling family the basic law is always known; it is
expected where no trustworthy $f$ exists but field data are abundant, and it
must be tested on such a case before the map is claimed complete. For the map
to be comparable across studies, the protocol must always be reported with
the number: the open equation $f$ and the way it is incomplete, the horizon
$T$, the test-data distribution, the ANN architecture and training, and the
split $(A,D)$ beside $\KR$.

The philosophical reading and the measured reading coincide. The universe is a
system with all its variables; our open equation admits only some of them,
and many fine variables cannot yet be sensed with the instruments we have.
Their trace appears in the residual: the ANN reads the letter although it
cannot sense the sender, and $\delta$ admits the part of the letter even the
ANN cannot read. The closed equation is not wrong; it is narrow --- sovereign
in the cleaned laboratory of paper ($K<0.05$), while most of nature, from air
drag onwards, already lies in the combined region, and part of it in the
chaotic region whose limit must be admitted. Lyapunov asks ``how chaotic is
this nature?''; $\KR$ asks ``how much of this nature does not enter our open
equation, so that it must be carried by the ANN and admitted as $\delta$?''
The second question is the one a practitioner must answer before choosing a
strategy, and it now has a number and a map.

\section{Limitations and agenda}

The evidence is deliberately stated with its limits. Both tests use simulated
data; the Lorenz test uses one system, one form of incompleteness (parameter
error, not a missing mechanism), random-box initial states that include
transients, no measurement noise, and three seeds. The falling regimes are
simple two-dimensional models built for this analysis (a fluttering plate, a
square die, Fourier gusts), not measurements of real bodies; on field data the
values of $K$ will change, and it is the ordering of the regions that is
tested here. Permutation entropy is high ($0.68$) at $\rho=20$--$22$ although
the attractor is a fixed point, a reminder that the classical comparators have
limits of their own. The framework's name and the thresholds are working
choices, open to correction.

The agenda that would strengthen or refute the claim is concrete: initial
states on the attractor only; a second and third system (R\"ossler, H\'enon, a
billiard); an $f$ that loses a mechanism rather than a parameter value;
measurement noise; comparison with finite-time Lyapunov exponents, which are
expected to track $\KR$ better in cases like $\rho=100$; a case with no
trusted $f$ to populate the ANN-alone region; and, decisively, field data ---
a room-temperature sensor record and a materials case --- where the combined
strategy is compared against $\Delta$-learning, APHYNITY/universal
differential equations, and Kennedy--O'Hagan discrepancy modelling on the same
data. Companion manuscripts will present the full framework and the field
evidence; this paper locks the measure and the map.

\section{Conclusion}
Analysis of nature as open equation (simulation) $+$ ANN $+$ $\delta$ joins
the differential-equation path and the data path into one equation whose
laboratory is iterative computation and whose approximation does not force.
From inside that equation, $\KR=\sqrt{A^{2}+D^{2}}$ measures the relative load
carried by ANN${}+\delta$. It grows with chaos and correlates strongly with
Lyapunov-type detectors, yet it is provably relative to the chosen equation,
horizon, and protocol --- and precisely therefore it can serve as the compass
of a decision map: $f(x)$ alone where $K$ is tiny, the combined form where
$K$ is moderate and $D$ small, the ANN alone where no equation is trusted,
and an admitted predictability limit where $D$ remains large. Detect first,
then solve: that is the contribution offered for testing.

\end{document}